# *Evaluating Storage and I/O Efficiency of Geospatial Data Formats*

Fangzheng Lyu
*Department of Geography*
*Virginia Tech*
Blacksburg, VA, United States
fangzheng@vt.edu

***Abstract* — Geospatial data is the foundation of modern GIScience. On one hand, with the rapid growth and advancement of sensing technologies (e.g., remote sensing, social sensing), the volume of geospatial data has increased exponentially, reaching unprecedented spatial and temporal granularity and scale. On the other hand, with the growing adoption of AI, geospatial foundation models, and large-scale geocomputation, there is an increasing demand to efficiently manage and leverage these large geospatial datasets within scalable computational systems. As a result, the storage efficiency and input/output (I/O) efficiency of geospatial data formats are becoming increasingly important for improving both storage utilization and computational performance. This paper evaluates the storage and I/O efficiency of commonly used geospatial data formats by 1) assessing their theoretical efficiency based on data representation and access patterns and 2) evaluate their performance using representative data samples. Our results show that, despite the well-established ecosystem of current geospatial data formats, there remain inefficiencies in both storage and I/O of the current geospatial data format. These findings highlight the need for improved data format design and suggest potential directions for developing more efficient and scalable geospatial data representations in computer system.**

## I. INTRODUCTION

Geospatial data is the foundation of GIScience. The “3Vs” of big data—volume, velocity, and variety—are especially evident in geospatial data [1]. In particular, the volume of geospatial data has grown significantly due to advances in sensing technologies (e.g., remote sensing data, sensor network data, volunteered geographic information data) with increasingly refined spatial and temporal granularity and scale [2]–[4]. Meanwhile, the advancement of GeoAI models, especially geospatial foundation models and generative models, requires large-scale geospatial data as training input, making data I/O and storage critical bottlenecks [5].

As a result, efficient data management has become increasingly important in geospatial domains. From a storage perspective, more efficient data formats can significantly reduce storage requirements, which is critical for both large-scale computing clusters and smaller devices. Improved storage efficiency also enables faster data transmission, such as transferring data over the internet or from edge sensor to the cloud. From a data input/output (I/O) perspective, efficient data access can substantially reduce processing time for geospatial analysis. This is particularly important for real-time applications and decision-making scenarios, such as emergency response and disaster management. In addition, I/O performance has become a key bottleneck in large-scale geospatial AI models, where data loading effiency limits scalability. To address this gap, there have been efforts to optimize data formats. For example, Cloud Optimized GeoTIFF (COG) is designed to enable more efficient workflows in cloud environments [6] and Hierarchical Data Format version 5 (HDF5) is developed for managing large-scale numerical datasets [7].

Commonly used geospatial data formats, such as GeoTIFF for raster data and shapefile for vector data, are supported by well-established ecosystems but are not optimized for storage and I/O efficiency. While these limitations are manageable for small-scale analysis, they become significant bottlenecks as data volume and complexity grow. Therefore, evaluating the storage and I/O efficiency of commonly used geospatial data formats is a critical first step for acknowledging the existing gaps of the current geospatial data landscape and providing evidence for future development of storage- and I/O-efficient data format for geospatial data.

## II. THEORETICAL FOUNDATIONS OF DATA STORAGE AND I/O EFFICIENCY

To evaluate the current landscape of geospatial data formats, this paper first establishes a theoretical foundation of the key factors related to storage and I/O efficiency.

### *A. Geospatial Data Storage Efficiency*

Storage efficiency refers to the ability of a data format to minimize the physical storage size while preserving the information content of the data. In geospatial data, storage efficiency is primarily dependent on several key factors. First, data representation plays a fundamental role. The number of bits used to represent each value (e.g., 8 bits, 16 bits) directly affects storage size. Choosing appropriate data types based on the required precision can significantly reduce storage without losing information. Second, compression methods are critical. Lossless compression techniques (e.g., 7Zip, DEFLATE) can reduce file size by reducing redundancy in spatial or attribute data [8]. More advanced formats further improve efficiency by applying compression in a structured way (e.g., chunk-based storage architecture for Zarr), which better captures spatial or statistical patterns in the data. Third, data compression ratio is impacted by the data layout and organization. Structured formats that organize data into hierarchy or chunks can better exploit local similarity, while unstructured storage layouts often result in lower compression efficiency [9]. Finally, data redundancy and metadata overhead also affect storage efficiency. Repeated storage of geometry, attributes, or metadata (as seen in some legacy formats) can increase file size unnecessarily. More efficient formats aim to minimize redundancy through shared structures or encoding strategies.

Overall, storage efficiency is largely decided by how well a data format balances data precision, compression, and structural design.

### *B. Geospatial Data I/O Efficiency*

Similarly, I/O efficiency refers to the ability of a data format to minimize data transfer, latency, and memory usage during read and write operations. In geospatial data processing, I/O efficiency is often a key bottleneck, especially for large-scale analysis and high-performance computing workflows. First, data layout and access granularity play a central role. Formats that store data in an unstructured way typically require reading large portions or the entire dataset, even when a small subset is required, which could significantly increase the I/O cost. Second, indexing and data organization affect how efficiently geospatial data can be retrieved. Spatial indexing (e.g., R-tree) or column-based indexing allows faster querying and filtering without scanning the full dataset [10]. Third, compression and decompression algorithm influences I/O performance. While compression reduces storage size and data transfer volume, it introduces computational overhead during decompression, leading to potential slow in the I/O operation. Fourth, parallelism and system compatibility are critical for scalability. Formats that support parallel I/O allow multiple processes to read and write data simultaneously, which is critical in distributed and High-performance Computing (HPC) environments [11]. Lastly, the I/O speed is also dependent on the selection of different programming language (e.g., Python, C++) and how the I/O library are implemented.

I/O efficiency is a multidimension problem that are determined by not only the geospatial data format (i.e., data layout, indexing algorithm, compression) but also the system and runtime environment.

## III. CURRENT GEOSPATIAL DATA LANDSCAPE

### *A. Data and Runtime Environment Setup*

To evaluate storage efficiency and I/O performance across geospatial data formats, I benchmarked one vector dataset and one raster dataset. For the vector data, I use a land use and land cover dataset for Blacksburg, Virginia. The dataset is stored in shapefile format, occupies 4.16 MB on disk, and represents a typical vector dataset used in GIS (see Figure 1a). For the raster data, I select a single band (thermal infrared band 10) from Landsat 8 Collection 1 Level-2 data acquired over southwest Virginia/northern North Carolina (path 17, row 35) on 2022-08-05 (see Figure 1b). The raster has a width of 7,691 pixels and a height of 7,831 pixels, with each pixel stored as a uint16 (16-bit unsigned integer). The dataset is stored in GeoTIFF format and represents a typical example of geospatial raster data commonly used in remote sensing and GIS analysis.

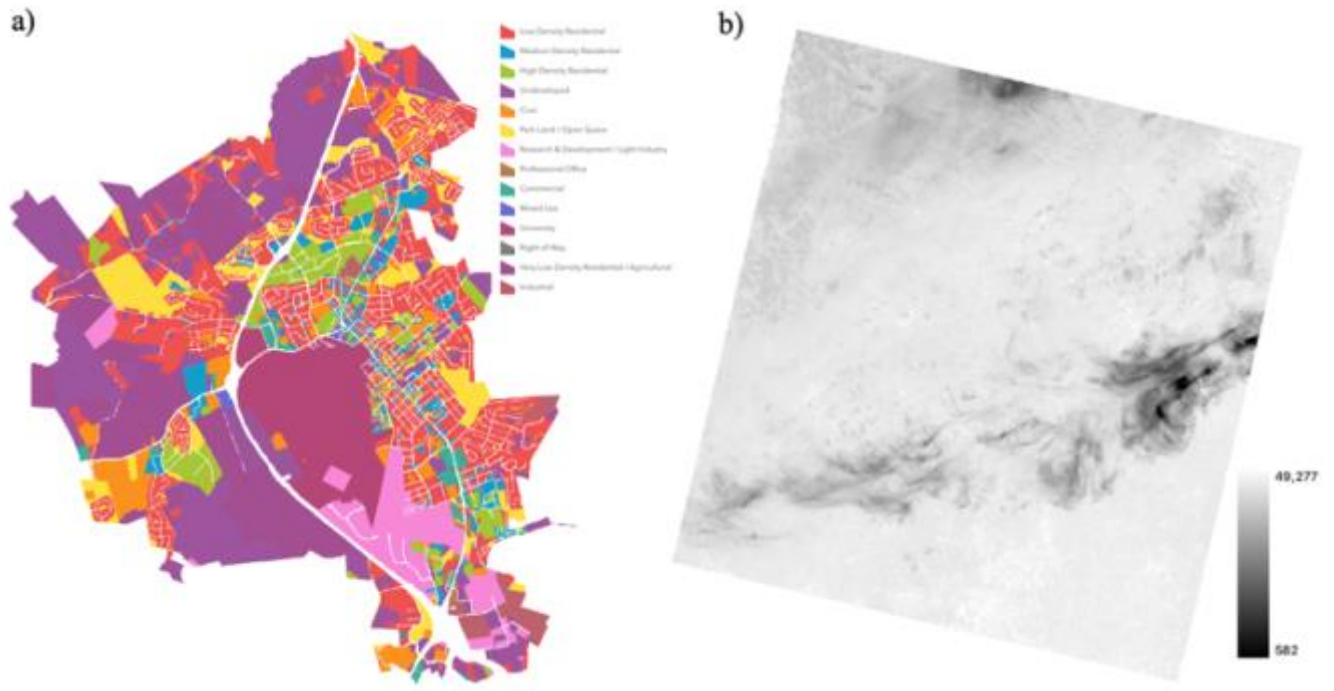

Fig. 1. Vector and raster data used in the experiment.

To evaluate the performance of different data formats, I first convert the datasets into several commonly used geospatial data formats. For the raster data, I first load the original GeoTIFF file into memory as a NumPy array and then re-encode the same array into each target format using each format’s native writer with and without compression. For the vector data, I read the Shapefile features (geometry and attributes) once and write the same feature set into selected vector data format before measuring storage size and I/O performance. It is worth noting that no additional data cleaning, redundancy removal, or precision reduction is applied in this process. As a result, there remains potential for further reduction in storage size and improvement in I/O efficiency.

In particular, for the vector data, Shapefile, GeoJSON, npy, and npz are selected in the experiment. And for the raster data, I consider GeoTIFF, TIFF, HDF5, Zarr, npy, and npz. Except for npy and npz, these formats represent the current landscape of commonly used geospatial data formats. The npy and npz formats are designed for storing NumPy arrays and are included for comparison. Compression is an important factor in reducing storage size and affecting I/O speed. In this study, I conduct experiments both with and without compression. Specifically, I use gzip (based on the DEFLATE algorithm), a widely used lossless compression method, for the compressed cases. To evaluate I/O performance, I measure both read and write times for each format. Each experiment is repeated three times, and the average time is reported.

All experiments are conducted on a Macbook laptop system with an Apple M1 Pro (10-core CPU), 16 GB of memory, using Python and Python libraries including NumPy 2.0.2, h5py 3.14.0, Zarr 2.18.2, numcodecs 0.12.1, and rasterio 1.4.3.

### *B. Vector Data*

Vector data represent a major component of geospatial data science. In the current geospatial vector data ecosystem, the shapefile remains the most widely used data format. A shapefile typically consists of multiple associated files with different extensions (e.g., .shp, .shx, .dbf, .prj) and it is widely supported across mainstream desktop GIS tools (e.g., ArcGIS Pro, QGIS, GRASS), cloud GIS platforms (e.g., Google Earth Engine, ArcGIS Online), and programming environments (e.g., Python, R) through corresponding libraries/packages. Compared to raster data, vector datasets are often smaller in size, and therefore storage and I/O efficiency have traditionally been a lower priority compared to usability and reliability. However, with the increasing availability of fine-grained data and the growing use of image segmentation outputs that generate large volumes of vector features, vector datasets can also become large nowadays.

Thus, it is important to evaluate the storage and I/O performance of shapefiles and other commonly used vector data formats. Table 1 presents the experimental results. Compared to npy and npz format, the storage and I/O performance of shapefiles is not desirable. While the difference in storage size is relatively small, there is a clear gap in both read and write speed, particularly for write operations, where the performance difference is significant. Another commonly used vector data format, GeoJSON, performs worse than shapefile in both storage and I/O efficiency. Although GeoJSON is lightweight, widely supported, and human-readable, using it to store large geospatial datasets leads to increased storage requirements and slower I/O performance.

The performance of npy and npz data format is similar, with npy showing slightly better performance in this experiment. However, these formats are primarily designed for NumPy array storage and lack native geospatial support, making them less suitable as general-purpose geospatial data formats. Overall, these results suggest a need for more efficient vector data formats that can better support large-scale geospatial data processing.

TABLE I. VECTOR DATA STROAGE AND I/O PERFORMANCE

| Format | Compression | Size (MiB) | Mean Write (MiB/s) | Mean Read (MiB/s) |
| --- | --- | --- | --- | --- |
| shapefile | gzip | 1.457635 | 13.34 | 15.32 |
| shapefile | none | 4.156316 | 20.69 | 15.45 |
| geojson | gzip | 1.821108 | 4.90 | 16.21 |
| geojson | none | 7.849166 | 6.46 | 20.23 |
| npy | gzip | **1.376649** | 27.43 | **58.63** |
| npy | none | 3.908248 | **146.83** | 48.62 |
| npz | gzip | 1.376740 | 27.04 | 43.46 |
| npz | none | 3.908376 | 140.66 | 48.07 |

### *C. Raster Data*

Raster data represent another major component of geospatial data science and are widely used in remote data and its downstream data products. Among existing formats, GeoTIFF is one of the most commonly used raster data formats. GeoTIFF extends the standard TIFF format by embedding georeferencing information within the file, enabling seamless integration with GIS tools and workflows [12]. However, GeoTIFF and related TIFF-based formats are not specifically optimized for storage and I/O efficiency, especially for large-scale data processing. As raster datasets continue to grow in size and resolution, efficient storage and fast data access become increasingly important. Table 2 presents the experimental results for raster data formats.

Regarding the storage size, all formats show similar performance without compression, as they store the same underlying data. When compression is applied, HDF5 achieve smaller file sizes compared to TIFF-based formats, indicating better compression efficiency as it is designed to store and organize large amounts of data [7]. And similar to the data storage efficiency, HDF5 achieves the overall highest read and write speeds. Overall, among the commonly used raster data formats, HDF5 demonstrates better performance than TIFF, while TIFF and Zarr show comparable performance in terms of storage and I/O efficiency in this experiment. Meanwhile, the performance of npy and npz is comparable to HDF5. Similar to the vector case, npy and npz store raster information in numpy array and these formats lack native geospatial support and are not suitable as general-purpose raster data formats.

Compared to vector data, raster data (e.g., remote sensing data) are often much larger in scale. As a result, storage efficiency and I/O performance are critical. While traditional formats such as TIFF provide reliability and overall solid storage and I/O performance, formats such as HDF5 offer improved storage efficiency and faster I/O operations, showing advantages for large-scale geospatial data processing. In addition, as the amount of geospatial raster data continue to increase, there is strong need for new raster data formats that support both lossless and lossy compression to further improve storage and I/O efficiency for large-scale geospatial datasets.

TABLE II. RASTER DATA STORAGE AND I/O PERFORMANCE

| Format | Compression | Size (MiB) | Mean Write (MiB/s) | Mean Read (MiB/s) |
| --- | --- | --- | --- | --- |
| tiff | gzip | 67.653957 | 264.11 | 774.69 |
| tiff | none | 114.876459 | 664.13 | 9981.51 |
| hdf5 | gzip | **63.152343** | 52.79 | 220.25 |
| hdf5 | none | 114.878168 | **5198.13** | 7405.57 |
| zarr | gzip | 64.674204 | 47.39 | 185.94 |
| zarr | none | 115.083245 | 1576.11 | 2340.34 |
| npy | gzip | 67.637487 | 53.93 | 203.03 |
| npy | none | 114.876337 | 737.25 | **10065.37** |
| npz | gzip | 67.637579 | 54.01 | 225.59 |
| npz | none | 114.876465 | 1974.86 | 2164.48 |

## IV. CONCLUDING DISCUSSION

This study evaluates the storage and I/O efficiency of commonly used geospatial data formats from both theoretical and experimental perspectives. The results reveal a clear gap between current geospatial data formats and the needs of new data format for large-scale geospatial workflows. While widely used formats such as GeoTIFF and shapefile provide strong useability and reliability, they are not optimized for storage efficiency or high-performance I/O.

Across both vector and raster data, numerical data type (i.e. npy, npz) and HDF5 show better I/O performance and improved storage efficiency. However, those numeric data often type lack native geospatial support. This highlights a need for data and I/O efficient geospatial-grounded data formats to meet the need for modern computational requirements, particularly in HPC and GeoAI applications. Future work should focus on developing loss-free and lossy geospatial data formats that integrate efficient data representation, structured compression, and scalable I/O to better support large-scale geospatial data processing.

## Data Availability Statement

The data used in this study is available at http://doi.org/10.6084/m9.figshare.32065785